\documentclass[11pt,a4paper]{article}
\usepackage[margin=0.92in]{geometry}
\usepackage{fontspec}
\usepackage{amsmath,amssymb,graphicx,booktabs,array,tabularx}
\usepackage{microtype}
\usepackage[numbers,sort&compress]{natbib}
\usepackage{authblk}
\usepackage{caption}
\usepackage{xurl}
\usepackage[colorlinks=true,linkcolor=blue!45!black,citecolor=blue!45!black,urlcolor=blue!55!black]{hyperref}
\usepackage{xcolor}
\hypersetup{pdftitle={BanglaMedKG: An Integrated Knowledge Graph of Bangladeshi Medicinal Plants for Biomedical Knowledge Exploration},pdfauthor={Sumaiya Islam}}
\newcommand{\GraphNodes}{52,628}
\newcommand{\GraphEdges}{158,952}
\newcommand{\UniqueTriples}{154,597}
\newcommand{\PlantCount}{1,390}
\newcommand{\CompoundCount}{32,811}
\newcommand{\StructureCount}{29,622}
\newcommand{\TargetCount}{2,739}
\newcommand{\DiseaseCount}{2,964}
\newcommand{\PlantsCompounds}{946}
\newcommand{\PlantsTargets}{828}
\newcommand{\PlantsDiseaseTargets}{770}
\newcommand{\CompoundTargets}{2,709}
\newcommand{\WithInChIKey}{30,132}

\title{BanglaMedKG: An Integrated Knowledge Graph of Bangladeshi Medicinal Plants for Biomedical Knowledge Exploration}
\author{Sumaiya Islam}
\affil{University of Dhaka, Bangladesh}
\date{November 25, 2026}

\begin{document}
\maketitle
\begin{abstract}
Information about Bangladeshi medicinal plants is distributed across regional plant catalogues, natural-product occurrence resources, and biomedical databases. These sources describe different kinds of evidence and cannot be interpreted as interchangeable treatment claims. We present BanglaMedKG, an integrated knowledge graph that connects \PlantCount{} plant records to compound occurrences, ChEMBL bioactivity targets, disease associations, and literature-curated traditional uses. The expanded graph contains \GraphNodes{} nodes across 12 node types and \GraphEdges{} directed evidence edges, corresponding to \UniqueTriples{} distinct head--relation--tail triples. Its \CompoundCount{} compound-name records include \WithInChIKey{} records with InChIKeys, representing \StructureCount{} distinct resolved structures. Additional layers represent genes, pathways, drug identities and indications, phenotypes, chemical classes, and side effects. We document source integration, identifier handling, coverage gaps, and differences between the evidence tables and graph serialization. An interactive explorer exposes complete plant--compound--target--disease paths for \PlantsDiseaseTargets{} plants. Exploratory analyses assess target overlap against recorded traditional uses and indications propagated from drug compounds. A target-set size baseline outperforms both association-weighted overlap and a hypergeometric transformation, demonstrating the importance of simple structural controls. BanglaMedKG supports evidence inspection and computational hypothesis generation; its paths and exploratory scores do not establish plant efficacy, safety, or prospective drug-discovery performance.
\end{abstract}


\section{Introduction}
Medicinal-plant knowledge connects local descriptions of use with chemical and biological observations collected under very different conditions. A regional plant catalogue may describe a preparation used for an ailment, a natural-product resource may record a compound isolated from the same species, and a bioactivity database may associate that compound with an assay target. Linking these observations can help researchers inspect possible explanations and select questions for further study. Such linkage requires preserving the distinctions between a reported traditional use, an experimentally measured activity, a gene--disease association, and an established therapeutic indication.

Bangladesh has existing medicinal-plant resources on which an integrated representation can build. MPDB 2.0 organizes plant descriptions, ailments, active compounds, and publication identifiers \citep{MPDB2021}. GreenMolBD assembles plant-derived molecules, computed descriptors, and pharmacological information \citep{GreenMolBD2022}. Building on these resources, we organize a locally assembled plant catalogue as entry points to explicit, inspectable biomedical evidence paths.

Knowledge-graph resources provide useful precedents for this integration. TCMKD combines traditional-medicine entities with molecular information and analytical tools \citep{TCMKD2025}, while OREGANO integrates heterogeneous pharmacological knowledge for computational repurposing \citep{OREGANO2023}. BanglaMedKG follows this resource-oriented approach using Bangladeshi plant records as entry points. It retains a separate traditional-use layer and supplements the core plant--compound--target--disease chain with contextual biological and pharmacological layers.

This paper contributes a documented resource, its evidence model, and an audit of analyses already performed on it. Specifically, we describe the integration pipeline and graph schema; quantify coverage, identifier redundancy, and provenance limitations; and provide a public explorer together with reproducible audit code and archived exploratory score arrays. The present evaluation characterizes resource coverage and fixed overlap scores. Predictive model development and experimental follow-up remain future work.

\section{Related work}
\paragraph{Plant and natural-product resources.}
MPDB 2.0 is a direct source for the regional plant and traditional-use layers \citep{MPDB2021}. Its authors distinguish the literature used for Bangladeshi plant descriptions from a separate search for active compounds, and acknowledge that chemical composition was often reported from other countries. GreenMolBD already connects Bangladeshi plant chemistry with target and disease information \citep{GreenMolBD2022}. IMPPAT 2.0 provides an extensive example of regional plant--phytochemical--therapeutic-use curation for India \citep{IMPPAT2023}. LOTUS organizes referenced structure--organism occurrences and supplies the global occurrence information used here \citep{LOTUS2022}. BanglaMedKG integrates these kinds of information into a typed graph; a systematic overlap analysis against other plant resources remains outside the present study.

\paragraph{Traditional-medicine graphs and predictive methods.}
TCMKD motivates the combination of molecular paths, similarity analysis, enrichment, and interactive retrieval \citep{TCMKD2025}. HTINet2 addresses herb--target prediction with knowledge-graph embeddings and a graph neural network \citep{HTINet2024}; HGHDA addresses herb--disease association prediction with a dual-channel hypergraph model \citep{HGHDA2024}. These works motivate future predictive tasks. Their published performance is not directly comparable to our fixed overlap scores because the entities, labels, and evaluation protocols differ.

\paragraph{Graphs for drug discovery.}
OREGANO provides a model for integrating pharmacological context beyond compound--target interactions \citep{OREGANO2023}. TxGNN demonstrates learned drug-indication ranking with a disease-focused evaluation design \citep{TxGNN2024}. Evidence-generation research further illustrates the difference between displaying graph paths and validating their biological relevance against experimental observations \citep{Evidence2024}. BanglaMedKG supplies linked evidence and exploratory analyses that can inform the definition and evaluation of future predictive tasks.

\section{Data sources and integration}
\subsection{Regional plant records}
The starting table contains 1,207 plant records obtained from Medicinal Plants of Bangladesh (MPB 3.1), including scientific names, families, vernacular names, growth habit, utilized parts, and traditional-use prose \citep{MPB31}. MPDB 2.0 supplies additional records, structured ailment fields, compound names, and PubMed identifiers \citep{MPDB2021}. The collection script retrieves MPDB records through a paginated query endpoint. Cross-source matching uses the lowercased genus and species tokens after removing authorship strings; repeated MPDB records are combined by taking unions of list-valued fields.

The merged table contains \PlantCount{} distinct scientific-name strings: 851 records from MPB alone, 356 matched across sources, and 183 additional MPDB records. The MPB contribution therefore totals 1,207 records, while the merged MPDB contribution totals 539 records after the pipeline's matching and merging. The latter is an implementation-level count and should not be confused with the 557 species reported for the original MPDB 2.0 publication. No taxonomic authority was used to resolve all synonyms; the plant-node count is consequently a count of retained catalogue records rather than a certified count of distinct accepted taxa.

\subsection{Compound occurrences and chemical identifiers}
The MPDB compound strings are parsed into name-normalized keys, with rules for chemical names that contain commas and a separate table of 71 suspect fragments. LOTUS/Wikidata occurrence queries extend chemical coverage using plant binomials \citep{LOTUS2022}. PubChem name resolution supplies additional PubChem CIDs and InChIKeys \citep{PubChem2025}. Compound keys remain name based: structural identifiers support downstream matching, but compounds sharing an InChIKey are not universally merged into a single node.

The two occurrence tables contain 5,953 MPDB rows and 52,133 LOTUS/Wikidata rows. Their union comprises 57,457 distinct plant--compound pairs. The compound table contains \CompoundCount{} name-keyed records, of which \WithInChIKey{} have an InChIKey and 29,232 have a PubChem CID. The resolved InChIKeys represent \StructureCount{} distinct values; 510 additional name records therefore share a resolved identifier with another record. These are identifier redundancies requiring further chemical curation, rather than evidence of additional unique molecules.

Source provenance is recorded at several resolutions. All 5,953 MPDB occurrence rows have a nonempty source-PMID field, but this field originates from plant-level compound lists and is not independently adjudicated for every pair. Among the LOTUS rows, 17,648 contain a DOI or PMID, including 5,747 with a PMID. The citation-recovery script samples one reference per plant--compound pair and resolves reference entities through Wikidata. A reference field therefore documents a retrieved association; it does not constitute a fresh review of the cited chemical experiment. Further, an occurrence reported for a species in another geography does not demonstrate that a locally collected specimen has the same composition or concentration.

\subsection{Bioactivity targets and disease associations}
InChIKeys are mapped to ChEMBL molecule identifiers, after which the pipeline retrieves activity records with pChEMBL values of at least 5 \citep{ChEMBL2024}. It aggregates records by compound and ChEMBL target, retaining maximum pChEMBL, activity counts, assay and measurement types, document counts, and document identifiers. The threshold is an activity filter, not a claim of clinical potency or confirmed direct binding.

The resulting 16,086 compound--target rows involve \CompoundTargets{} compound keys and \TargetCount{} ChEMBL target records. ChEMBL targets include single proteins, protein complexes, cell lines, organisms, and other assay systems. In this dataset, only 7,125 activity rows are assigned to the \texttt{SINGLE PROTEIN} category, while 6,116 are assigned to cell lines. Moreover, 1,203 target records lack a UniProt accession. We retain this heterogeneity explicitly; the stored graph relation \texttt{BINDS} should be read as an activity association at the available target resolution, not universally as a measured ligand--protein binding event.

Human targets with a UniProt accession or gene symbol are searched in the Open Targets Platform and linked to Ensembl genes \citep{OpenTargets2023}. The implementation selects the first returned target hit, then retains at most the top 50 disease associations per target with association scores of at least 0.30. This step produces 12,684 edges between 752 target identifiers and \DiseaseCount{} disease or phenotype identifiers. Search-hit selection and the top-50 cap are practical integration choices whose effects require further validation. An association score records evidence of a target--disease relationship; it does not specify that changing the target in either direction will treat the disease.

\subsection{Traditional-use normalization}
All 3,757 plant--ailment rows in the traditional layer originate from the MPDB 2.0 ailment field. MPB free-text use descriptions remain available in the plant table but are not converted into this structured edge table. The normalization script adjusts spelling variants and removes selected qualifiers before searching the Ontology Lookup Service \citep{OLS4}. Mondo, HPO, and EFO identifiers provide links to disease and phenotype vocabularies \citep{Mondo,HPO2024}.

Of 1,141 raw ailment terms, 554 receive an identifier: 216 are labeled exact, 96 synonym, and 242 fuzzy. The other 587 remain unmapped. These labels describe the automatic lookup procedure, not expert-validated mapping accuracy. Unmapped terms may reflect spelling, scope, retrieval, or conceptual mismatch and cannot all be attributed to culturally unique concepts. Several raw terms map to the same identifier, producing 382 distinct ailment nodes. After unmapped rows are omitted, the graph stores 2,728 traditional-use evidence edges. Ailment and disease nodes remain separate typed entities even when their underlying ontology identifiers coincide.

\subsection{Additional biological and pharmacological layers}
The extension uses UniProt for gene annotations \citep{UniProt2023} and Reactome human UniProt mappings for pathway membership \citep{Reactome2024}. Gene nodes are keyed by retained gene symbols and include available UniProt and Ensembl annotations. ChEMBL mechanism records supply 35 explicit action-type edges, including agonist, antagonist, and inhibitor relations. ChEMBL molecules with maximum development phase 4 generate 112 drug nodes, joined to compound records through exact ChEMBL molecule identifiers.

The associated drug-indication table contains 3,006 records covering multiple development phases. Only 361 indication records have indication-specific maximum phase 4; approval of a molecule for one use does not imply approval for every listed indication. Mondo cross-references connect graph diseases to HPO disease annotations, yielding 33,319 disease--phenotype evidence edges \citep{HPO2024,Mondo}. Exact PubChem cross-references attach ChEBI classes to compound records \citep{ChEBI2016}. Exact PubChem matching connects drug nodes to SIDER 4.1 side effects \citep{SIDER2016}. The SIDER source release is dated October 21, 2015, while extension tables record retrieval on October 20, 2026. These drug-specific annotations cannot establish the safety of a whole plant or preparation.

\section{Graph representation and resource characterization}
\subsection{Evidence graph and semantics}
\begin{figure}[tb]
\centering
\includegraphics[width=\textwidth]{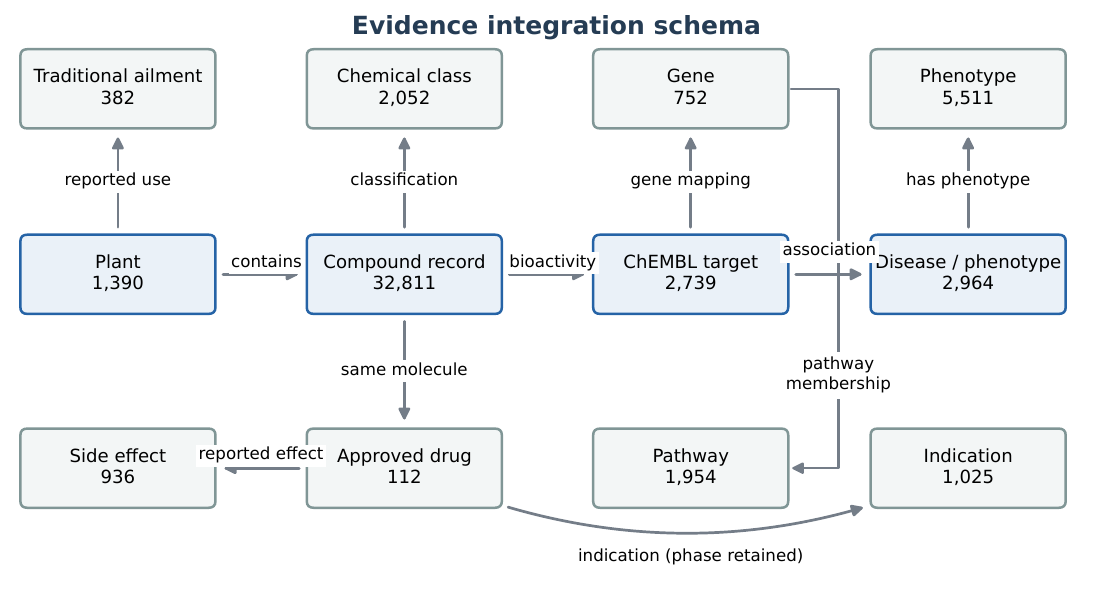}
\caption{BanglaMedKG's 12 node types and principal connection families. Counts are nodes, not independent biological observations. Arrows describe retrieved evidence and mapping relations. Explicit compound--target action annotations supplement the central bioactivity relation and are omitted from the drawing for clarity.}
\label{fig:schema}
\end{figure}

BanglaMedKG is stored as a NetworkX directed multigraph. Node identifiers use a type-qualified key, such as \texttt{Plant::}\emph{scientific name} or \texttt{Target::CHEMBL402}. This convention prevents string collisions across entity types. Parallel edges retain repeated support or distinct evidence contexts, rather than forcing each node pair into a single association. Figure~\ref{fig:schema} summarizes the integration schema, with readable semantic labels.

\begin{table}[tb]
\centering\small
\begin{tabular}{lr@{\hspace{1.1cm}}lr}
\toprule
Node type & Count & Node type & Count \\
\midrule
Plant & 1,390 & Compound record & 32,811 \\
ChEMBL target record & 2,739 & Disease/phenotype & 2,964 \\
Traditional ailment & 382 & Gene & 752 \\
Pathway & 1,954 & Drug & 112 \\
Indication & 1,025 & Phenotype & 5,511 \\
Chemical class & 2,052 & Side effect & 936 \\
\bottomrule
\end{tabular}

\caption{Node inventory of the audited expanded graph. Compound and target entries are retained database records; diseases and phenotypes are not collapsed into a single clinical ontology.}
\label{tab:nodes}
\end{table}

The expanded graph contains \GraphNodes{} nodes and \GraphEdges{} evidence edges across 19 stored relation labels (Tables~\ref{tab:nodes} and~\ref{tab:edges}). Deduplicating by head, relation, and tail gives \UniqueTriples{} triples, with 4,355 additional parallel evidence edges. The core graph contains 40,286 nodes and 89,584 edges. The expansion adds 12,342 nodes and 69,368 edges. It preserves the core tables and introduces additional context rather than replacing existing associations.

\begin{table}[tb]
\centering\footnotesize
\begin{tabular}{p{3.45cm}p{4.8cm}p{3.7cm}r}
\toprule
Endpoints & Stored relation & Source & Edges \\
\midrule
Plant--compound & {\scriptsize CONTAINS} & MPDB; LOTUS/Wikidata & 58,086 \\
Plant--ailment & {\scriptsize TREATS} & MPDB; OLS4 mapping & 2,728 \\
Compound--target & {\scriptsize BINDS} & ChEMBL bioactivity & 16,086 \\
Target--disease & {\scriptsize LINKED\_TO} & Open Targets & 12,684 \\
Target--gene & {\scriptsize ENCODES} & ChEMBL; UniProt & 752 \\
Gene--pathway & {\scriptsize PARTICIPATES\_IN} & Reactome & 16,472 \\
Compound--target action & {\scriptsize 8 action labels} & ChEMBL mechanisms & 35 \\
Compound--drug identity & {\scriptsize SAME\_AS\_APPROVED\_DRUG} & ChEMBL & 112 \\
Drug--indication & {\scriptsize INDICATED\_FOR} & ChEMBL (all phases) & 3,006 \\
Disease--phenotype & {\scriptsize HAS\_PHENOTYPE} & Mondo; HPO & 33,319 \\
Compound--class & {\scriptsize IS\_A} & ChEBI & 12,699 \\
Drug--side effect & {\scriptsize HAS\_SIDE\_EFFECT} & SIDER 4.1 & 2,973 \\
\midrule
Total & & & 158,952 \\
\bottomrule
\end{tabular}

\caption{Evidence-edge inventory. Counts include parallel evidence. The stored labels are reproduced for compatibility: \texttt{TREATS} records reported traditional use, \texttt{BINDS} includes heterogeneous bioactivity, and target-to-gene \texttt{ENCODES} is a legacy label for an identifier mapping, not the biological direction of gene encoding.}
\label{tab:edges}
\end{table}

Several implementation labels require careful interpretation. In particular, the target-to-gene relation is serialized as \texttt{ENCODES}, although its direction is target to gene. It functions as a mapping in this version; a future schema should rename it or reverse its direction. Similarly, \texttt{TREATS} denotes a reported traditional indication, and \texttt{INDICATED\_FOR} includes investigational indications. These naming choices are documented here so that downstream users can avoid converting database labels into unsupported therapeutic statements.

\subsection{Coverage and evidence preservation}
\begin{figure}[tb]
\centering
\includegraphics[width=\textwidth]{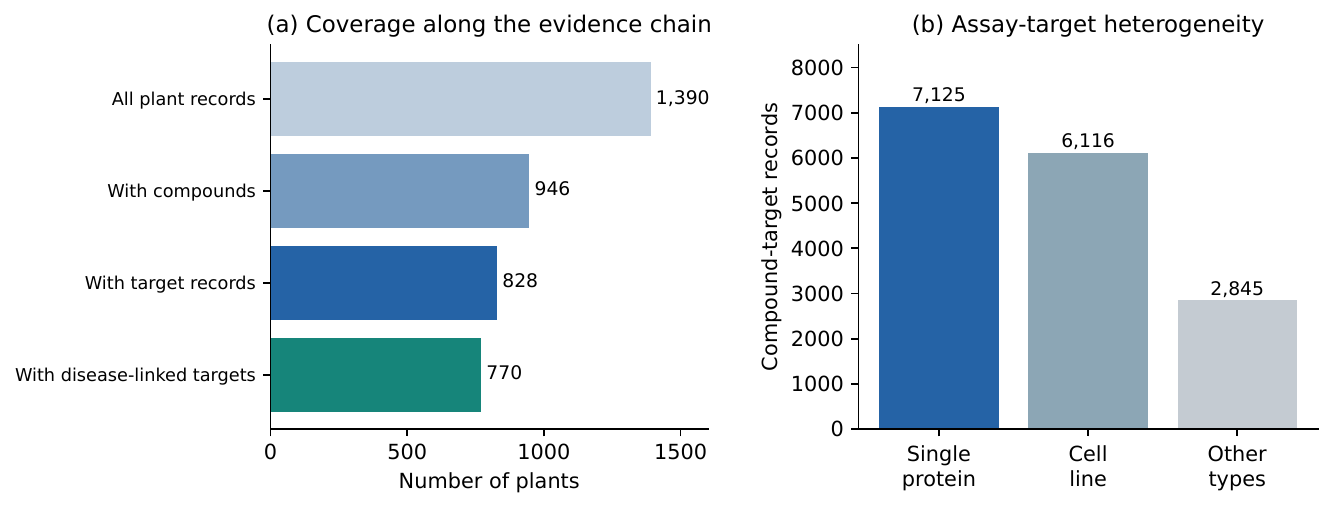}
\caption{Resource coverage and assay heterogeneity. (a) The number of plants decreases at each step of the evidence chain. (b) Compound--target edges include single proteins, cell lines, and other ChEMBL target categories; all 16,086 records should not be interpreted as direct protein binding.}
\label{fig:coverage}
\end{figure}

Molecular coverage narrows along the graph. Of \PlantCount{} plant records, \PlantsCompounds{} have at least one compound occurrence, \PlantsTargets{} reach a ChEMBL target record, and \PlantsDiseaseTargets{} reach a target with an Open Targets disease association (Figure~\ref{fig:coverage}). Only 2,709 of the 32,811 compound keys appear in the activity table. These gaps constrain both exploration and potential predictive evaluation: the complete plant catalogue is substantially larger than the subset for which the full evidence chain is available.

The expanded graph has 400 weakly connected components, including 378 isolated nodes; its largest component contains 52,160 nodes. Retaining isolated plant or other entity records preserves catalogue coverage, but such records do not acquire molecular evidence merely by being present in the graph. The resource should therefore be filtered by evidence availability for each downstream task.

Provenance is more detailed in the CSVs than in the serialized graph. For example, compound--target document identifiers are retained in the edge table but are not copied into the core graph edges. The serialized graph also omits several retrieval dates and mapping fields available in the extension tables. Accordingly, reproducible evidence inspection should join graph endpoints back to the appropriate source table; the pickle alone is not a complete provenance archive. Our audit records CSV schemas, field completeness, input hashes, and graph summaries and rebuilds the expanded graph from the existing tables to check consistency.

\section{Exploration tools and existing analyses}
\subsection{Interactive path exploration}
The public explorer is available at \url{https://sumayabee.github.io/banglamedkg-explorer/}, with source and static assets at \url{https://github.com/SuMayaBee/banglamedkg-explorer}. Its local index contains 770 plants with at least one complete plant--compound--target--disease path. Per-plant JSON assets and incremental branch expansion allow users to inspect a selected path without loading the entire network into one view. Optional branches expose chemical classes, drug identities, indications, side effects, genes, pathways, and phenotypes.

An existing export contains 100 complete paths with compound identifiers, occurrence provenance, assay summaries, target annotations, and association scores. One recorded example connects \emph{Acorus calamus} L. to $\alpha$-asarone, ChEMBL target CHEMBL402 (HMGCR), and HP\_0003124 (hypercholesterolemia). The exported maximum pChEMBL is 7.44 and the target--phenotype association score is 0.74. This is an example of a traceable database path. It does not demonstrate that a plant preparation changes cholesterol levels, or that the compound's exposure, selectivity, and action direction support that use.

A local natural-language query prototype is also implemented over the graph. It provides an additional interface to the same stored relationships. No language-model accuracy, hallucination, usability, or clinical-safety evaluation is available, so the prototype is described as implementation functionality rather than an evaluated research result.

\subsection{Similarity and enrichment utilities}
Plant similarity is computed with Jaccard overlap over either compound-key sets or reachable target-record sets. For sets $A$ and $B$, the score is $J(A,B)=|A\cap B|/|A\cup B|$. The stored output contains 4,063 compound-based and 3,890 target-based neighbor records. Disease similarity uses cosine similarity between vectors of Open Targets association scores across targets, producing 14,514 neighbor records. These similarities describe resource overlap, which is affected by chemical aliases and unequal study coverage; they do not establish interchangeable treatments.

Existing enrichment utilities query Enrichr with target gene symbols using the GO Biological Process 2023 and KEGG 2021 Human libraries \citep{Enrichr2016}. The local output contains 6,163 GO and 5,724 KEGG rows after the script's selection rules. A separate target-overlap analysis uses a hypergeometric test, Benjamini--Hochberg adjustment \citep{BH1995}, and heuristic gene-symbol family collapsing. It stores 140 candidate rows. That pipeline adjusts over pairs with nonzero overlap, so the saved adjusted values should not be described as correction over every possible plant--disease pair. Among 2,652 deduplicated mapped traditional claims, the saved verdicts contain no significant-support category: 1,059 lack a disease in the target data, 506 lack sufficient plant targets, 342 have no shared targets, 183 are marked underpowered, and 562 are not significant. These outputs document analytical capability and current limitations; they do not substantiate confirmed mechanisms for traditional remedies.

\section{Exploratory baseline assessment}
\subsection{Scores and reference sets}
We inspect previously computed overlap scores to characterize what the resource can support before training a predictive model. For a plant $p$, let $T_p$ be the union of ChEMBL target records reached through its compounds. For a disease or phenotype $d$, let $T_d$ be the corresponding Open Targets target set and $a(t,d)$ its association score. The association-weighted overlap is
\begin{equation}
 S_{\mathrm{overlap}}(p,d)=\sum_{t\in T_p\cap T_d} a(t,d).
\end{equation}
A size-only baseline ignores which targets overlap:
\begin{equation}
 S_{\mathrm{size}}(p,d)=|T_p|\,|T_d|.
\end{equation}
The hypergeometric transformation accounts for the sizes of the two target sets under an exchangeable-draw model:
\begin{equation}
 \begin{aligned}
 S_{\mathrm{hyper}}(p,d)&=-\log_{10}\!\left(\max\left\{\Pr[X\geq k],10^{-300}\right\}\right),\\
 X&\sim\operatorname{Hypergeom}(N,|T_d|,|T_p|),\qquad k=|T_p\cap T_d|.
 \end{aligned}
\end{equation}
Here $N=2,739$ is the union of reachable ChEMBL target records and disease-linked targets in the original scoring script. For $k=0$, the score is zero. Because this universe includes non-protein assay targets, it is an operational graph-record background rather than a homogeneous universe of human proteins. The transformation controls set size under this model; it does not eliminate all annotation, family, publication, or assay bias.

The traditional-use reference set (A) comprises 1,185 distinct plant--ontology pairs, covering 336 plants and 110 identifiers. Pairs are retained only when the plant has reachable targets and the ailment identifier exactly matches an identifier in the disease-association table. Exact, synonym, and fuzzy mappings are all included. The traditional edges are not used by the overlap scorer. This separation avoids direct use of the scored labels, but does not establish independence between the underlying ethnobotanical and pharmacological literature.

The second reference set (A2) comprises 4,415 distinct plant--disease proxy pairs, covering 227 plants and 227 disease identifiers. A pair is included when a plant contains a compound whose ChEMBL drug identity has an indication matching the disease vocabulary. Indication IDs are aligned by normalizing EFO/MONDO separators. The original calculation includes all indication phases. Restricting the underlying indication records to phase 4 would leave 615 propagated plant--disease pairs, but no new score evaluation on that restricted set is reported here. We therefore call A2 an \emph{indication-propagation proxy}, not a reference set of clinically established plant treatments.

\subsection{Evaluation and results}
For each reference-positive occurrence, the original script samples five disease identifiers for the same plant, rejecting a pair if it belongs to that experiment's positive set. Sampling is with replacement, so repeated unobserved pairs can occur. These comparison pairs are unobserved associations, not verified biological negatives. The resulting evaluation arrays contain 1,185 positives and 5,925 comparisons for A, and 4,415 positives and 22,075 comparisons for A2. The same arrays are used across the three scorers within each experiment.

We report the area under the receiver operating characteristic curve (AUROC) and average precision (AP). AUROC measures pairwise score discrimination, with half credit for tied scores \citep{AUC1982}. AP summarizes precision over recall increments; it is not identical to a trapezoidal area under the precision--recall curve. The archived JSON keys label AP as \texttt{pr}, but the implementation calls \texttt{average\_precision\_score}. The nominal positive fraction in each sampled evaluation is $1/6$; AP depends on this artificial sampling ratio. We independently recomputed AUROC and AP from the archived labels and scores and reproduced all values in Table~\ref{tab:baseline}.

\begin{table}[tb]
\centering\small
\begin{tabular}{lrrrr}
\toprule
& \multicolumn{2}{c}{Traditional use (A)} & \multicolumn{2}{c}{Indication proxy (A2)} \\
\cmidrule(lr){2-3}\cmidrule(lr){4-5}
Score & AUROC & AP & AUROC & AP \\
\midrule
Association-weighted overlap & 0.653 & 0.304 & 0.731 & 0.456 \\
Hypergeometric transform & 0.635 & 0.244 & 0.685 & 0.356 \\
Target-set size product & 0.704 & 0.363 & 0.788 & 0.487 \\
\bottomrule
\end{tabular}

\caption{Recomputed metrics from archived exploratory score arrays. All scorers use the same sampled pairs within each reference set. A2 includes investigational indications propagated to plants. These numbers measure discrimination against sampled unobserved pairs, not treatment accuracy or prospective discovery success.}
\label{tab:baseline}
\end{table}

\begin{figure}[tb]
\centering
\includegraphics[width=\textwidth]{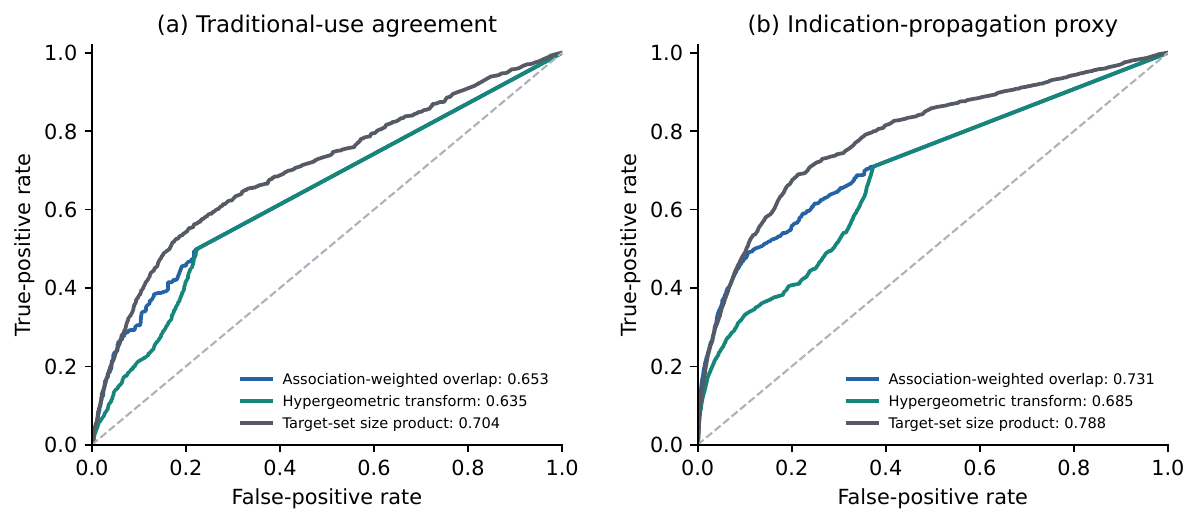}
\caption{ROC curves reconstructed from archived labels and scores. The size-only baseline performs best for both traditional-use agreement and the indication-propagation proxy. Above-diagonal curves show discrimination under this sampling scheme; they do not independently validate biological mechanisms.}
\label{fig:roc}
\end{figure}

The size-only baseline ranks highest in both reference sets (Figure~\ref{fig:roc}). In A, its AUROC is 0.704, compared with 0.653 for weighted overlap and 0.635 for the hypergeometric transformation. In A2, the corresponding values are 0.788, 0.731, and 0.685. The same ordering holds for AP. These results establish that the two overlap scores do not improve on this simple structural baseline under the sampled protocol. They do not identify whether popularity reflects annotation bias, biological breadth, reference-set construction, or a combination of these effects. No confidence intervals, paired significance tests, or repeated negative-sampling evaluations accompany the original runs; differences are therefore reported descriptively.

Two additional historical diagnostics are retained with narrower interpretations in Appendix~\ref{app:diagnostics}: a disease-endpoint shuffle and a comparison by drug-approval era. Neither supplies a confirmatory significance test or a temporal prediction result. Their explicit limitations are part of the resource audit, rather than evidence that the present method has passed those stronger tests.

\section{Discussion and limitations}
\paragraph{Use in drug-discovery research.}
BanglaMedKG can support the early stages of natural-product investigation: locating compounds reported in a plant, tracing measured activity to disease-associated targets, inspecting related pathways, and identifying missing evidence. Drug-identity and side-effect annotations add context for compounds already connected to medicines. A useful candidate output is an inspectable hypothesis with its evidence path and unresolved assumptions. The present resource does not rank validated new drugs, infer a safe formulation, establish exposure, or predict therapeutic benefit from target overlap alone.

\paragraph{Identity, semantics, and provenance.}
Taxonomic synonym resolution and chemical structure deduplication remain incomplete. ChEMBL target types span several biological resolutions, and mappings to Open Targets use a search procedure that has not been fully adjudicated. The graph's disease, indication, ailment, and phenotype nodes remain distinct typed vocabularies; matching identifiers where available does not supply a complete ontology alignment. Moreover, evidence-table fields are not all preserved in graph serialization. These limitations motivate explicit field-level audits and conservative interpretations of graph edges.

\paragraph{Traditional knowledge and regional relevance.}
Traditional-use records are literature-curated reports, not clinical outcomes or independently collected field observations. Molecular research may itself be motivated by those uses, so agreement is not necessarily independent corroboration. The original MPDB authors also caution that compound reports drawn from other countries may not represent local metabolite composition \citep{MPDB2021}. Plant part, preparation, dose, geography, and route of administration are not consistently linked to the molecular paths. Source attribution should therefore remain visible, and ontology normalization should not be treated as replacing the meaning of the original use descriptions. No new interviews, specimen collection, or human-subject study was undertaken for this integration.

\paragraph{Evaluation scope.}
The exploratory labels and sampled comparisons do not define a therapeutic efficacy benchmark. A2 compounds may be clinically used for an indication without the source plant being an effective treatment, and most of the included indication rows are investigational. The hypergeometric background combines different target categories. The shuffle protocol and approval-era stratification do not repair these limitations. A future benchmark would require reviewed labels, fixed pair identities, appropriate negative or positive-unlabeled evaluation, uncertainty estimates, and a task-specific leakage audit. A genuine temporal assessment would additionally require evidence dates and removal of all post-cutoff information relevant to the evaluated task. A more complex model is not guaranteed to improve these results.

\paragraph{Availability and reproducibility.}
The public GitHub repository exposes the explorer and its static assets. The accompanying local manuscript package contains audit code, CSV schemas and SHA-256 manifests, verified reference metadata, and archived score arrays. The graph can be rebuilt from the existing local source tables, and the audit checks node attributes and edge-attribute multisets against the stored serialization. Original collection scripts depend on live services and do not pin every upstream release. The complete tables and graph have not been established as a separately licensed archival public deposition in this version. Source-specific redistribution conditions and a durable release should be settled before describing the full resource as openly downloadable. Appendix~\ref{app:reproducibility} distinguishes current reproducibility from these release requirements.

\section{Conclusion}
BanglaMedKG connects Bangladeshi medicinal-plant records to chemical occurrences, heterogeneous bioactivity evidence, disease associations, traditional uses, and additional pharmacological context. The resource contains \GraphNodes{} nodes and \GraphEdges{} evidence edges and provides complete molecular paths for \PlantsDiseaseTargets{} plants through an interactive explorer. Its audit exposes unresolved identities, unequal coverage, and evidence semantics that matter for downstream interpretation. The existing exploratory analyses show that a simple target-set size baseline exceeds two overlap-based scorers, establishing a useful reference point rather than a claim of therapeutic prediction. The resource provides a documented starting point for further curation, transparent evidence inspection, and carefully designed computational drug-discovery studies.

\paragraph{AI assistance.}
AI-assisted tools were used for code inspection, numerical checks, figure generation, and manuscript drafting. The accompanying verification files record which results were independently recomputed and which historical outputs remain exploratory.

\appendix
\section{Audit of the historical shuffle and approval-era diagnostics}
\label{app:diagnostics}
\subsection{Disease-endpoint shuffle (B)}
\begin{figure}[tb]
\centering
\includegraphics[width=\textwidth]{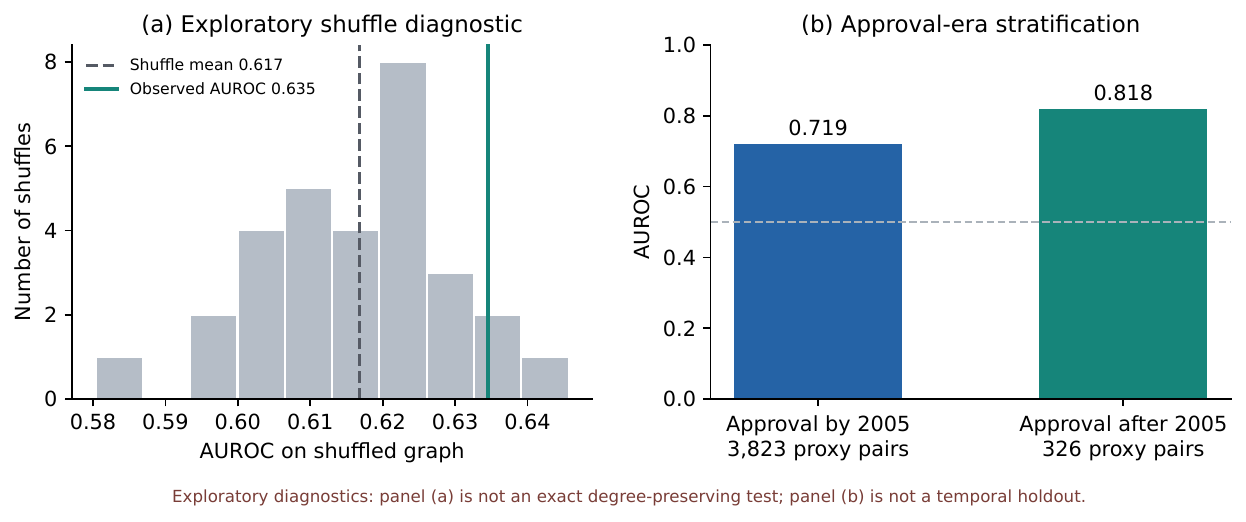}
\caption{Historical exploratory diagnostics with corrected interpretations. (a) Hypergeometric AUROC over 30 disease-endpoint shuffles. The observed score is near the upper end of the shuffled distribution, but the procedure is not an exact degree-preserving significance test. (b) Current-graph scores grouped by molecule approval era. No evidence-time cutoff or temporal training split was applied.}
\label{fig:diagnostics}
\end{figure}

The original script performs 30 shuffles of the disease endpoint column of the target--disease edge list. It then converts the shuffled associations into target sets per disease and reevaluates overlap. The archived hypergeometric AUROC values have mean 0.6168 and population standard deviation 0.0133, compared with the observed value of 0.6346. One shuffled value equals or exceeds the observed score. The original reported exceedance fraction is $1/30=0.0333$. Using the conventional plus-one Monte Carlo expression \citep{Permutation2010} gives
\begin{equation}
 \widehat p=\frac{1+\#\{S_b\geq S_{\mathrm{obs}}\}}{1+B}
 =\frac{2}{31}\approx0.0645.
\end{equation}
Even that expression is only a diagnostic here. Negative comparison pairs are resampled in each shuffled run rather than held fixed, and duplicated shuffled target--disease edges collapse when converted to sets. Consequently, degrees in the deduplicated graph are not exactly preserved. In addition, the original raw-score comparison uses an association-weighted score for the real graph and an unweighted overlap count for shuffled graphs. This is not a like-for-like raw-score null. We retain the hypergeometric distribution in Figure~\ref{fig:diagnostics} for transparency, but do not claim statistical significance or independent biological validity from this procedure.

\subsection{Approval-era stratification (C)}
ChEMBL first-approval years are nonempty for 99 of the 112 drug records. The original script assigns each A2 plant--disease pair the earliest first-approval year among contributing drug identities with a known year. It groups 3,823 pairs into approval by 2005 and 326 into approval after 2005; the other 266 A2 pairs have no contributing known year. Their stored association-weighted AUROCs are 0.719 and 0.818, respectively. Hypergeometric AUROCs are 0.669 and 0.773.

All scores use the current graph, and no pre-2005 training graph is constructed. Further, a molecule's first approval is not the date of approval or discovery of a particular indication, and the indication records include multiple development phases. The negative sampler rejects only the current era's positive set, so an observed proxy from the other era can be sampled as a comparison. The archived C output retains aggregate metrics but no per-pair score arrays for independent metric reconstruction. We verified the era-group sizes from current CSV joins and traced the implementation, but treat the AUROCs as historical descriptive outputs. The difference between eras does not establish future prediction, temporal robustness, or superiority on newer therapeutic discoveries.

\section{Reproducibility boundaries}
\label{app:reproducibility}
The audit reads CSVs with a CSV parser rather than counting physical lines, which can overcount records containing quoted line breaks. It distinguishes raw rows, unique endpoint pairs, graph evidence edges, and unique typed triples. It also verifies that duplicated core tables under the pipeline and core-export directories contain the same parsed records. Rebuilding the graph is an offline operation over the current local tables; this checks the serialization, not the validity of each upstream biological assertion.

For A and A2, the archived arrays permit exact recovery of AUROC and AP. They preserve binary labels and scores but not plant--disease pair identities. The original script initializes random seeds but constructs lists from Python sets, so process-dependent ordering can change later random sampling. Re-running the original sampler is therefore not guaranteed to reproduce the archived arrays. The accompanying audit preserves the originals, checks their metrics, and hashes their inputs rather than claiming stronger end-to-end experimental reproducibility.

The current CSV snapshot is retained in the parent project. The manuscript source archive contains only the files needed to compile the paper; it does not grant redistribution rights to upstream datasets or include third-party article PDFs. A full public data release should record upstream versions, define data-specific licensing, retain citation and mapping evidence, and replace untrusted-pickle exchange with a documented tabular or graph interchange representation.

\bibliographystyle{unsrtnat}
\bibliography{references}
\end{document}